%% file: main.tex
\documentclass[sigconf]{acmart}
\graphicspath{{figure/}}
\usepackage{multirow}
\usepackage{colortbl}
\definecolor{RGCDblue}{RGB}{232,235,255}
\AtBeginDocument{%
  }

\copyrightyear{2027}
\acmYear{2027}
\setcopyright{cc}
\setcctype{by}
\acmConference[KDD '27]{Proceedings of the 33rd ACM SIGKDD Conference on Knowledge Discovery and Data Mining V.1}{August 01--05, 2027}{San Jose, CA, USA}
\acmBooktitle{Proceedings of the 33rd ACM SIGKDD Conference on Knowledge Discovery and Data Mining V.1 (KDD '27), August 01--05, 2027, San Jose, CA, USA}
\acmDOI{10.1145/3862868.3871484}
\acmISBN{979-8-4007-3134-1/2027/08}
\begin{document}

\title[LiveCast: Probabilistic Future-State Forecasting for Survival-Based Watch-Time Prediction]{LiveCast: Probabilistic Future-State Forecasting for Survival-Based Watch-Time Prediction}

\author{Xiaolan Zhu}
\authornote{Equal contribution.}
\affiliation{
  \institution{Kuaishou Technology}
  \city{Beijing}
  \country{China}
}
\email{zhuxiaolan@kuaishou.com}

\author{Yuchen Wang}
\authornotemark[1]
\affiliation{
  \institution{Kuaishou Technology}
  \city{Beijing}
  \country{China}
}
\email{wangyuchen11@kuaishou.com}

\author{Xueliang Wang}
\affiliation{
  \institution{Kuaishou Technology}
  \city{Beijing}
  \country{China}
}
\email{wangxueliang03@kuaishou.com}

\author{Yifan Wang}
\affiliation{
  \institution{Kuaishou Technology}
  \city{Beijing}
  \country{China}
}
\email{wangyifan24@kuaishou.com}

\author{Chengwen Fan}
\affiliation{
  \institution{Kuaishou Technology}
  \city{Beijing}
  \country{China}
}
\email{fanchengwen@kuaishou.com}

\author{Xiaoyu Zhang}
\affiliation{
  \institution{Kuaishou Technology}
  \city{Beijing}
  \country{China}
}
\email{zhangxiaoyu@kuaishou.com}

\author{Shijun Wang}
\authornote{Corresponding author.}
\affiliation{
  \institution{Kuaishou Technology}
  \city{Beijing}
  \country{China}
}
\email{wangshijun03@kuaishou.com}

\author{Lantao Hu}
\affiliation{
  \institution{Kuaishou Technology}
  \city{Beijing}
  \country{China}
}
\email{hulantao@kuaishou.com}

\renewcommand{\shortauthors}{Zhu et al.}

\input{section/abstract}




\maketitle

\input{section/intro}
\input{section/related_works}
\input{section/formulation}
\input{section/model}
\input{section/experiments}
\input{section/conclusion}

\bibliographystyle{ACM-Reference-Format}
\balance
\bibliography{references}

\input{section/appendix}

\end{document}

%% file: section/abstract.tex
\begin{abstract}
Watch-time prediction is a key problem in live-streaming recommendation, but it is fundamentally more challenging than prediction for static content. After a user enters a live room, the stream continues to evolve: content, popularity, and interaction intensity may change rapidly, and these future dynamics can significantly affect user retention and exit behavior. Most existing watch-time models rely primarily on historical or exposure-time observations, and thus fail to explicitly account for the uncertainty of post-entry live-stream state evolution.
We propose \textbf{LiveCast}, a unified framework that integrates probabilistic future-state forecasting with discrete-time survival analysis by marginalizing the watch-time distribution over latent future trajectories.
A multi-scale historical encoder represents observed live-stream history at two temporal scales: a long-term baseline and short-term evolution, while a probabilistic future-state forecaster generates multiple candidate future trajectories with confidence scores. A survival-based watch-time predictor further takes these candidate trajectories and their confidence scores as inputs to model the stage-wise retention and exit process through stage-specific exit hazards. The predictor employs the intra-trajectory temporal correspondence module to capture the stage-specific effects of future states and the inter-trajectory distributional correspondence module to preserve uncertainty across candidate trajectories in the final watch-time distribution. An asynchronous dual-stream training scheme keeps future-state supervision consistent with the information available during online serving.
Offline experiments on large-scale live-streaming recommendation data show that LiveCast outperforms state-of-the-art models in both pointwise watch-time prediction accuracy and ranking quality. An online A/B test in a production ranking system further validates the effectiveness of LiveCast for improving live-stream watch time.
\end{abstract}

%% file: section/intro.tex
\section{Introduction}

Watch-time prediction is central to live-streaming recommender systems because watch time directly reflects sustained engagement with recommended content~\cite{covington2016youtube,zhan2022d2q}.
Unlike a click, watch time captures consumption duration after entry and therefore provides an important ranking signal.
A typical live-streaming recommendation pipeline estimates both the probability of entering a live room and the subsequent watch time conditional on entry.

\begin{figure}[t]
  \centering
  \includegraphics[width=\columnwidth]{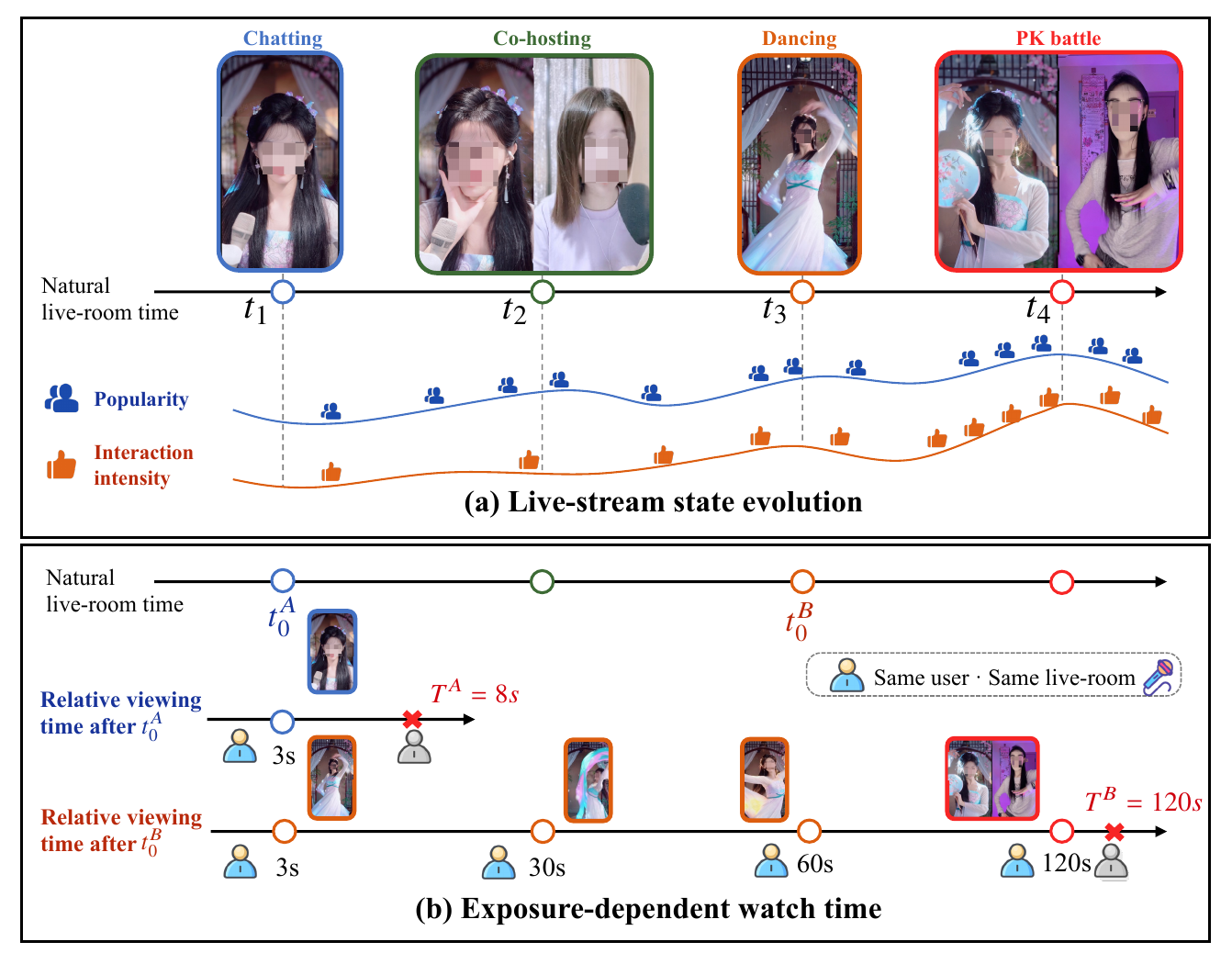}
  \caption{Motivation for trajectory-aware live-stream watch-time prediction.
(a) Live-room content, popularity, and interaction intensity evolve along the natural timeline
(b) Different exposure times for the same user--live-room pair lead
to different subsequent states and watch times.}
\label{fig:motivation}
\Description{Panel (a) shows the content of a live room transitioning from chatting to co-hosting, dancing, and a PK battle along the natural live-room timeline, with time-varying popularity and interaction intensity.
Panel (b) compares two exposures of the same user to the same live room. Exposure at t0A leads to 8 seconds of viewing, whereas exposure at t0B leads to 120 seconds.}
\end{figure}

Unlike static recommendation items such as short videos, image-and-text posts, and products, a live stream presents a content sequence that evolves continuously over time \cite{cao2024momentcross,guo2026roommatters,rappaz2021liverec}.
The content may transition among activities such as chatting, co-hosting, dancing, and PK battles, while popularity and interaction intensity also vary over time, as shown in Figure~\ref{fig:motivation}(a).
We use \emph{live-stream state} to denote the content semantics, interaction
feedback, and popularity statistics at a given time, and
\emph{live-stream state trajectory} (or \emph{trajectory}) for their
temporally ordered sequence.
Because different exposure times correspond to different current states and subsequent trajectories, the same user may exhibit markedly different viewing behavior in the same live room, as illustrated in Figure~\ref{fig:motivation}(b).

This dynamic nature distinguishes live-stream watch-time prediction from prediction in static-content settings.
Whether a user exits within a few seconds depends primarily on the current live-stream state upon entry and how well it matches the user's interests.
As viewing continues, retention for tens of seconds or longer becomes increasingly influenced by subsequent content, the interaction atmosphere, and changes in live-room popularity.
Watch time is therefore not a one-time response to a fixed item, but the outcome of the user's \emph{stage-wise retention or exit decisions} along the live-stream state trajectory.
Accurate live-stream watch-time prediction requires both characterizing the current state at the time of exposure and accounting for the possible future trajectories that the user may experience.

Existing studies have developed along two largely separate research directions.
One direction models live-stream states by encoding observed content or forecasting future content evolution and uses the resulting representations as request-level ranking features~\cite{deng2023contentctr,lu2025liveforesighter,cao2026foresight}.
These methods characterize the current live room and its possible evolution, but they do not explicitly model the stage-specific effects of future states on retention and exit behavior.
The other direction predicts watch time through regression~\cite{covington2016youtube,zhan2022d2q}, interval-based classification~\cite{lin2023tpm,sun2024cread}, or distributional and generative modeling~\cite{zhao2025egmn,ma2026gr,ma2026flowtime}.
These methods generally represent each item using a fixed representation available at exposure and condition the entire viewing outcome on this representation.
Consequently, they do not explicitly represent the sequence of live-stream states encountered during viewing.
Live-stream state modeling follows state evolution along the \emph{natural timeline}, whereas watch-time modeling describes viewing outcomes along the \emph{relative viewing timeline} anchored at exposure.
However, the \textbf{structural correspondence between these two timelines} remains largely unmodeled.

We characterize this structural correspondence at two levels.
At the first level, \textbf{intra-trajectory temporal correspondence} uses exposure time as an anchor to align each watch stage with relevant live-stream states at the corresponding relative positions of a future trajectory.
Only users retained until a given stage can experience the corresponding states.
For a given future trajectory, states at different positions should therefore contribute differently to exit-hazard estimation across watch stages, rather than be compressed into a single representation shared across all stages.
At the second level, \textbf{inter-trajectory distributional correspondence} accounts for uncertainty across plausible futures.
Given only the information available at exposure, subsequent state evolution remains uncertain and may be represented by multiple candidate trajectories.
Through intra-trajectory temporal correspondence, each candidate trajectory induces stage-specific exit hazards and thereby defines a conditional watch-time distribution.
The model then marginalizes these conditional distributions using the predicted trajectory confidence scores.
Compressing future-state predictions into a single ranking feature can discard both the alignment between future positions and watch stages within each trajectory and the uncertainty across alternative trajectories.

Building on these two levels of correspondence, we formulate live-stream watch-time prediction as a \textbf{discrete-time survival process} that marginalizes over latent future trajectories.
We propose \textbf{LiveCast}, a unified framework that integrates probabilistic future-state forecasting with stage-specific exit-hazard modeling.
LiveCast first employs a multi-scale historical encoder to represent the observed live-stream history at two temporal scales: a long-term baseline and short-term evolution.
Conditioned on the resulting multi-scale historical representation, a probabilistic future-state forecaster generates multiple candidate future trajectories and predicts a corresponding confidence score for each trajectory.

The intra-trajectory temporal correspondence module first estimates a history-conditioned baseline exit logit at each watch stage, then aligns predicted future-state positions with watch stages and computes trajectory-specific residual corrections to the baseline logits.
Each candidate trajectory consequently induces stage-specific exit hazards and a complete conditional watch-time distribution.
To establish inter-trajectory distributional correspondence, the predictor employs an inter-trajectory distributional correspondence module, which marginalizes these conditional distributions using the trajectory confidence scores produced by the probabilistic future-state forecaster as mixture weights.
Through these two modules, LiveCast preserves both the temporal alignment between future-state positions and watch stages within each trajectory and the uncertainty over future evolution across candidate trajectories.
LiveCast thus incorporates state evolution along the natural timeline of a live room into retention modeling along the relative viewing timeline of a user, and jointly estimates survival probabilities at multiple watch-time thresholds and the expected watch time.

To match online information availability, LiveCast adopts an asynchronous dual-stream training scheme.
The delayed future-state stream contains realized future-state trajectories and uses them to train the multi-scale historical encoder and the probabilistic future-state forecaster.
The real-time watch stream records the observed watch time, retrieves the trajectories and confidence scores generated by the model version recorded at exposure, treats them as fixed inputs, and trains only the survival-based watch-time predictor.
We evaluate LiveCast on large-scale live-streaming recommendation data.
Offline experiments show that LiveCast outperforms existing SOTA models in both pointwise watch-time prediction accuracy and ranking quality.
An online A/B test further evaluates the effects of LiveCast on live-stream watch time in a production ranking system.
This work makes four main contributions.
\begin{itemize}
\item \textbf{Dynamic watch-time formulation.} We revisit watch-time prediction for dynamic live-stream content and formulate it as a process in which users remain or exit stage by stage along latent future-state trajectories.
This formulation reveals a two-level structural correspondence between the natural timeline of a live room and the relative viewing timeline of a user.
\item \textbf{Unified framework.} We propose LiveCast, a unified framework that integrates probabilistic future-trajectory forecasting with discrete-time survival analysis.
LiveCast establishes intra-trajectory temporal correspondence and inter-tra\-jec\-tory distributional correspondence to align future-state positions with watch stages and marginalize uncertainty across candidate future trajectories over the complete watch-time distribution.
\item \textbf{Large-scale dataset.} We construct and will release a large-scale dual-stream live-streaming recommendation dataset.
The dataset contains room-level trajectories of multimodal content and statistical features, together with user-live-\linebreak stream interaction data containing watch-time labels.
\item \textbf{Evaluation.} Extensive offline experiments and an online A/B test validate the effectiveness of LiveCast. We also provide in-depth analysis of key factors
and underlying mechanisms driving the performance gains.
\end{itemize}

%% file: section/related_works.tex
\section{Related Work}

\subsection{Live-Streaming Recommendation}

Early live-streaming recommenders model room availability and interaction
histories. LiveRec~\cite{rappaz2021liverec} ranks available rooms from
user--streamer histories. LSEC-GNN~\cite{yu2021lsec} captures interactions
among users, streamers, and products, whereas TWINS~\cite{jin2022twins} models
two-sided histories between users and streamers. Together, these methods
improve candidate matching under changing room inventories and represent
long-term preferences across repeated interactions. However, their
collaborative representations summarize past behavior and do not capture
within-session state evolution.

Multimodal methods describe finer-grained live-stream states.
ContentCTR~\cite{deng2023contentctr} models multimodal sequences for frame-level
click prediction. Cross-modal alignment supports highlight
detection~\cite{deng2024highlight}. MMBee~\cite{deng2024mmbee} models behavior
graphs for gift prediction, whereas CENTR~\cite{lai2023centr} captures
viewer--topic co-evolution. These approaches demonstrate the value of
temporally evolving signals for representing the current live-stream context,
but their prediction targets do not address retention under future-state
evolution.

Recent work has begun to forecast live-stream content.
LiveForesighter~\cite{lu2025liveforesighter} generates future signals from
statistics and product sequences, while Cao et
al.~\cite{cao2026foresight} predict future Semantic IDs. These forecasts serve
as auxiliary ranking features; LiveCast instead treats multiple plausible
futures as latent conditions for stage-wise exit-risk modeling.

\subsection{Watch-Time Prediction}

Conventional watch-time models predict a scalar from fixed user--video
representations through regression, label transformation, or weighted
classification~\cite{covington2016youtube}. D2Q~\cite{zhan2022d2q} addresses
heavy-tailed labels through quantile transformation and causal correction,
while CWM~\cite{zhao2024cwm} corrects duration bias by modeling truncated
counterfactual watch time. These approaches improve robustness to label skew
and duration bias but retain fixed content representations without explicitly
describing stage-wise retention.

Ordinal methods discretize watch time into intervals. TPM models interval
dependencies through tree-structured classification~\cite{lin2023tpm}, CREAD
jointly learns interval boundaries and numerical
reconstruction~\cite{sun2024cread}, and SWaT~\cite{yang2025swat} estimates
playback-dependent probabilities along the video horizon. These methods retain
ordinal or progress-dependent structure but output point estimates.
Their temporal structure is imposed on the label space rather than the
evolving content.
Distributional and generative methods instead describe heterogeneous outcome
uncertainty beyond a single expectation:
CQE~\cite{lin2024cqe} estimates conditional quantiles,
EGMN~\cite{zhao2025egmn} combines exponential and Gaussian-mixture components,
Generative Regression~\cite{ma2026gr} predicts duration tokens
autoregressively, and FlowTime~\cite{ma2026flowtime} learns a continuous
distribution with personalized priors. Generic neural survival models
factorize event-time distributions across discrete stages or recurrent
hazards~\cite{gensheimer2019nnet,ren2019drsa}, but do not model evolving item
states in recommendation.

Most existing methods assume static content and condition outcome uncertainty
on fixed representations. LiveCast instead models the additional uncertainty
from unobserved future-state evolution and propagates it into the complete
watch-time distribution.

%% file: section/formulation.tex
\section{Preliminaries}

LiveCast builds on discrete-time survival modeling and distribution-level
marginalization. We introduce only the notation needed by our method.

\subsection{Discrete-Time Survival Modeling}

Following standard discrete-time survival modeling~\cite{gensheimer2019nnet,ren2019drsa}, let $T>0$ denote the complete watch time and $\mathbf{x}$ the information
available at prediction time. Given boundaries
$0=\tau_0<\tau_1<\cdots<\tau_{K-1}$, we discretize $T$ into
\begin{equation}
I_k=(\tau_{k-1},\tau_k],\quad k<K,
\qquad
I_K=(\tau_{K-1},+\infty).
\end{equation}
For $k<K$, the exit hazard $h_k(\mathbf{x})$, survival probability
$S_k(\mathbf{x})$, and interval probability $p_k(\mathbf{x})$ are defined as
follows:
\begin{equation}
\begin{aligned}
h_k(\mathbf{x})
&=P(T\in I_k\mid T>\tau_{k-1},\mathbf{x}),\\
S_k(\mathbf{x})
&=P(T>\tau_k\mid\mathbf{x})
=\prod_{j=1}^{k}\bigl(1-h_j(\mathbf{x})\bigr),\\
p_k(\mathbf{x})
&=S_{k-1}(\mathbf{x})h_k(\mathbf{x}),
\qquad S_0(\mathbf{x})=1.
\end{aligned}
\end{equation}
The tail mass is $p_K(\mathbf{x})=S_{K-1}(\mathbf{x})$, so
$\{p_k(\mathbf{x})\}_{k=1}^{K}$ forms a normalized watch-time distribution.
Given a representative duration $\mu_k$ for each interval, its expected watch
time is approximated by
\begin{equation}
\mathbb{E}[T\mid\mathbf{x}]
\approx \sum_{k=1}^{K}\mu_kp_k(\mathbf{x}).
\end{equation}

\subsection{Latent-Conditioned Survival Mixture}

Following mixture-based survival modeling
~\cite{nagpal2021deepsurvivalmachines}, suppose the outcome further depends on an unobserved condition $Z$,
approximated by $R$ hypotheses $Z^{(r)}$ with confidence scores
$\pi_r\geq0$ and $\sum_{r=1}^{R}\pi_r=1$. Each hypothesis induces hazards
$\{h_{k,r}\}_{k=1}^{K-1}$ and thus a conditional distribution
$\{p_{k,r}\}_{k=1}^{K}$ through the construction above. Marginalizing the
latent condition gives
\begin{equation}
p_k=\sum_{r=1}^{R}\pi_rp_{k,r},
\qquad
S_k=\sum_{r=1}^{R}\pi_rS_{k,r}.
\end{equation}
Thus, uncertainty over latent conditions is propagated by mixing their
complete survival distributions rather than their hazards.

%% file: section/model.tex
\section{Methodology}

\begin{figure*}[t]
  \centering
  \includegraphics[width=\textwidth]{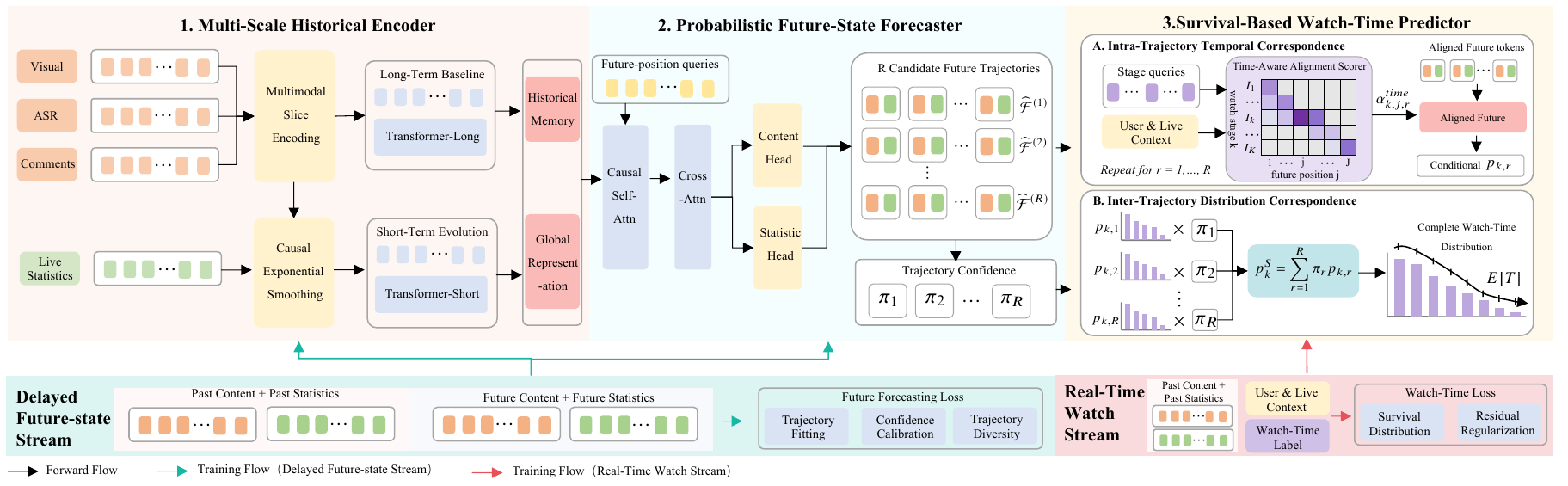}
  \caption{LiveCast architecture and dual-stream training. (1) The Multi-Scale
  Historical Encoder encodes past content and past statistics. (2) The Probabilistic Future-State Forecaster generates
  $R$ candidate future trajectories and trajectory confidences $\pi_r$.
  (3) The Survival-Based Watch-Time Predictor aligns future states with watch
  stages and marginalizes the conditional watch-time distributions using
  $\pi_r$. The Delayed Future-State Stream uses future content and future
  statistics to update (1) and (2); the Real-Time Watch Stream uses watch-time
  labels to update only (3), with exposure-time forecasts held fixed.}
  \Description{The LiveCast framework consists of a multi-scale historical
  trajectory encoder, probabilistic future-state forecasting with multiple
  candidate future trajectories, and survival-based watch-time prediction.
  A delayed future-state stream trains trajectory forecasting, while a
  real-time watch stream trains survival prediction.}
  \label{fig:framework}
\end{figure*}

LiveCast consists of a multi-scale historical encoder, a probabilistic
future-state forecaster, and a survival-based watch-time predictor. The
historical encoder extracts multi-scale live-stream states from the content
and statistical sequences. Based on these states, the future-state forecaster
generates multiple candidate future trajectories and their trajectory
confidences. The watch-time predictor then aligns each trajectory with the
user's watch stages and marginalizes the resulting conditional watch-time
distributions. Training employs a delayed future-state stream and a real-time
watch stream, with gradient propagation isolated between the two streams. The
overall framework is illustrated in Figure~\ref{fig:framework}.

\subsection{Problem Formulation}

Let $t_0$ be the prediction time for live room $l$. The model observes the
preceding multimodal content slices $\mathcal{C}^{-}_{l,t_0}$, recent
statistical slices $\mathcal{B}^{-}_{l,t_0}$, and static room features
$x_l^{\mathrm{static}}$:
\begin{equation}
\mathcal{H}^{-}_{l,t_0}
=
\left(
\mathcal{C}^{-}_{l,t_0}=\{x^{c,-}_i\}_{i=1}^{N},
\mathcal{B}^{-}_{l,t_0}=\{x^{b,-}_j\}_{j=1}^{M},
x_l^{\mathrm{static}}
\right).
\end{equation}
Each slice covers 30 seconds. We use $N=20$ content slices, containing visual,
ASR, and comment semantics, and the latest $M=5$ statistical slices,
containing entry and long-view statistics. In the delayed future-state stream,
the next $J=20$ slices form the observed target
$\mathcal{F}^{+}_{l,t_0}=\{f_j^+\}_{j=1}^{J}$; at inference they are unknown.
Because the post-exposure live-stream trajectory is unknown, the watch-time
distribution must marginalize over the latent future trajectory $\mathcal{F}$:
\begin{equation}
P(T\mid u,\mathcal{H}^{-})
=
\int P(T\mid u,\mathcal{H}^{-},\mathcal{F})
P(\mathcal{F}\mid\mathcal{H}^{-})\,d\mathcal{F}.
\end{equation}
The first factor describes user retention under a particular future, and the
second forecasts which futures are plausible from the observed history.
LiveCast learns these two factors from the real-time watch stream and the
delayed future-state stream, respectively, and connects them through predicted
trajectories.
We use the intervals defined in Section~3 and let $k^\star(T)$ be the interval
containing the observed watch time.

\subsection{Multi-Scale Historical Encoder}

\subsubsection{Multimodal Slice Encoding}

For content slice $i$, a gated fusion layer projects each modality to a shared
space and combines it with the relative positional embedding
$p_i^{\mathrm{rel}}=E_{\mathrm{pos}}[N-i]$:
\begin{equation}
\begin{aligned}
e_i^m
&=\operatorname{LN}(\operatorname{MLP}_m(x_i^m)),
&&m\in\{v,a,\mathrm{com}\},\\
\alpha_i^m
&=\operatorname{Softmax}_{m}
\!\left(w_g^\top\tanh(W_e e_i^m+b_g)\right),\\
s_i
&=\operatorname{LN}\!\left(
W_f\sum_m\alpha_i^m e_i^m+p_i^{\mathrm{rel}}\right).
\end{aligned}
\end{equation}
The weights $\alpha_i^m$ adapt the contribution of each modality to the
current slice, while the positional term retains its temporal location.
Consequently, $\{s_i\}_{i=1}^{N}$ describes both what occurred and when it
occurred in the historical live-stream trajectory.

\subsubsection{Long-Term Baseline and Short-Term Evolution}

We separate the long-term baseline from short-term evolution using causal
exponential smoothing:
\begin{equation}
\bar{s}_1=s_1,\qquad
\bar{s}_i=\rho\bar{s}_{i-1}+(1-\rho)s_i,\qquad
s_i^{\mathrm{dev}}=s_i-\bar{s}_i.
\end{equation}
The parameter $\rho$ sets the smoothing scale. The smoothed state
$\bar{s}_i$ captures the long-term baseline, while
$s_i^{\mathrm{dev}}$ highlights deviations associated with short-term
evolution. The long-term baseline path is divided into $G=N/B$ groups of
$B=5$ slices. Group averages are encoded by a Transformer~\cite{vaswani2017attention} and
pooled as
\begin{equation}
\begin{aligned}
g_q&=\frac{1}{B}\sum_{i=(q-1)B+1}^{qB}\bar{s}_i,\\
H_l^{\mathrm{long}}
&=\operatorname{Transformer}_{\mathrm{long}}
\bigl(\{g_q+p_q^{\mathrm{long}}\}_{q=1}^{G}\bigr),\\
z_l^{\mathrm{long}}
&=\operatorname{AttnPool}(H_l^{\mathrm{long}}),
\end{aligned}
\end{equation}
where $p_q^{\mathrm{long}}$ is a relative positional embedding. Coarse grouping
reduces the sequence length without discarding the order of the historical
long-term baseline: $H_l^{\mathrm{long}}$ retains the group-wise long-term
baseline process and $z_l^{\mathrm{long}}$ summarizes its overall level.
For short-term evolution, let $i_j=N-M+j$ and let $b_j$ be the processed
statistics aligned with content slice $i_j$. We encode both content and
statistical changes:
\begin{equation}
\begin{aligned}
\xi_{i_j}^{\mathrm{trans}}
&=\operatorname{MLP}_{\mathrm{trans}}
([s_{i_j-1};s_{i_j};s_{i_j}-s_{i_j-1};
s_{i_j}\odot s_{i_j-1}]),\\
\widetilde{h}_j^{\mathrm{short}}
&=\operatorname{LN}\!\left(
W_{\mathrm{short}}
[s_{i_j}^{\mathrm{dev}};\xi_{i_j}^{\mathrm{trans}};b_j;\Delta b_j]
+p_j^{\mathrm{short}}\right),\\
H_l^{\mathrm{short}}
&=\operatorname{Transformer}_{\mathrm{short}}
\bigl(\{\widetilde{h}_j^{\mathrm{short}}\}_{j=1}^{M}\bigr),\\
z_l^{\mathrm{short}}
&=\operatorname{AttnPool}(H_l^{\mathrm{short}}),
\end{aligned}
\end{equation}
where $p_j^{\mathrm{short}}$ is the short-term evolution positional embedding,
$\Delta b_1=\mathbf{0}$, and $\Delta b_j=b_j-b_{j-1}$.
$\xi_{i_j}^{\mathrm{trans}}$ explicitly compares adjacent content states, and
the short-term evolution representation further combines deviations from the long-term
baseline, current statistics, and their change. This representation
distinguishes a stable state from an apparently similar state whose engagement
is rapidly rising or declining. Let $\widetilde e_l$ denote the encoded static
room features. Finally, the encoder outputs a historical memory that preserves
temporal structure:
\begin{equation}
\mathcal{M}^{-}_{l,t_0}
=[\widetilde e_l;H_l^{\mathrm{long}};H_l^{\mathrm{short}}],
\end{equation}
and a global historical representation:
\begin{equation}
z^{-}_{l,t_0}
=[\widetilde e_l;z_l^{\mathrm{long}};z_l^{\mathrm{short}}].
\end{equation}

\subsection{Probabilistic Future-State Forecaster}

\subsubsection{Multi-Hypothesis Trajectory Generation}

The forecaster represents the unobserved future distribution with $R$
weighted trajectories:
\begin{equation}
\widehat{\mathcal{P}}_{l,t_0}^{F}
=
\left\{
\left(\widehat{\mathcal{F}}^{(r)}
=\{\widehat f_{j,r}\}_{j=1}^{J},\pi_r\right)
\right\}_{r=1}^{R},
\qquad
\pi_r\geq0,\quad\sum_{r=1}^{R}\pi_r=1.
\end{equation}
This discrete set $\widehat{\mathcal{P}}_{l,t_0}^{F}$ approximates the
otherwise intractable distribution over future-state evolution. Each
candidate trajectory $\widehat{\mathcal{F}}^{(r)}$ covers all future positions
$j=1,\ldots,J$, and $\pi_r$ is the trajectory confidence assigned to candidate
$r$ given the same history.
Learnable future-position queries
$q_{1:J}^{+}=[q_1^{+},\ldots,q_J^{+}]$ first exchange causal information and
then retrieve the historical memory $\mathcal{M}^{-}_{l,t_0}$. The hypothesis
embedding $e_r^{\mathrm{hyp}}$, shared across all positions of trajectory $r$,
maintains the identity of the candidate across the forecasting horizon:
\begin{equation}
\begin{aligned}
h_{1:J}^{+}
&=\operatorname{CrossAttn}
\bigl(\operatorname{CausalSelfAttn}(q_{1:J}^{+}),
\mathcal{M}^{-}_{l,t_0}\bigr),\\
\widehat h_{j,r}
&=g_{\mathrm{hyp}}([h_j^+;e_r^{\mathrm{hyp}};z^{-}_{l,t_0}]),\\
\widehat f_{j,r}
&=\bigl(\widehat y_{j,r}^{c,+},\widehat y_{j,r}^{b,+}\bigr)
=\bigl(g_c(\widehat h_{j,r}),g_b(\widehat h_{j,r})\bigr).
\end{aligned}
\end{equation}
The causal self-attention makes predictions at different future positions
internally coherent, whereas cross-attention retrieves position-relevant
evidence from the historical memory. Sharing $e_r^{\mathrm{hyp}}$ across all
positions keeps candidate $r$ on a consistent evolution path. The two output
heads $g_c$ and $g_b$ predict its content state
$\widehat y_{j,r}^{c,+}$ and statistical state
$\widehat y_{j,r}^{b,+}$, respectively.

\subsubsection{Forecast Supervision and Trajectory Confidence}

The delayed targets contain $J_c$ frozen multimodal content embeddings and
$J_b$ normalized statistical states. The trajectory cost averages cosine
distance for content and Huber loss~\cite{huber1964robust} for statistics over
their respective future positions. For candidate $r$, $D_r^c$ and $D_r^b$
denote its content and statistical prediction errors, respectively, and $D_r$
denotes their weighted sum:
\begin{equation}
\begin{aligned}
D_r^c
&=\frac{1}{J_c}\sum_{j=1}^{J_c}
\left(1-\cos(\widehat y_{j,r}^{c,+},y_j^{c,+})\right),\\
D_r^b
&=\frac{1}{J_b}\sum_{j=1}^{J_b}
\operatorname{Huber}(\widehat y_{j,r}^{b,+},y_j^{b,+}),\\
D_r&=\lambda_cD_r^c+\lambda_bD_r^b,
\end{aligned}
\end{equation}
where cosine distance focuses on content direction rather than embedding
magnitude, the Huber term is robust to occasional spikes in live-room
statistics, and the nonnegative coefficients $\lambda_c$ and $\lambda_b$
control the contributions of the two state spaces.

Because each history has only one realized future, we use a permutation-
invariant soft best-of-$R$ loss~\cite{bhattacharyya2018bestofmany}:
\begin{equation}
\mathcal{L}_{\mathrm{fit}}
\!=-\tau_F\log\!\left[
\frac{1}{R}\sum_{r=1}^{R}\exp(-D_r/\tau_F)\right],
\end{equation}
where $\mathcal{L}_{\mathrm{fit}}$ is the trajectory fitting loss,
$\tau_F>0$ is the soft-min temperature, and $R$ is the number of candidate
trajectories. The loss smoothly approximates $\min_r D_r$: it requires at
least one candidate to explain the observed future without assigning a fixed
semantic label to any candidate index. Trajectory confidence is predicted from
the complete trajectory and trained against distance-derived soft assignments:
\begin{equation}
\begin{aligned}
z_r^{\mathrm{hyp}}
&=\operatorname{AttnPool}
\bigl(\{E_{\mathrm{traj}}(\widehat f_{j,r},q_j^+)\}_{j=1}^{J}\bigr),\\
\pi_r
&=\operatorname{Softmax}_{r}
\bigl(g_\pi([z^{-}_{l,t_0};z_r^{\mathrm{hyp}}])\bigr),\\
\widetilde{\pi}_r
&=\operatorname{Softmax}_{r}(-D_r/\tau_M),\\
\mathcal{L}_{\mathrm{conf}}
&=D_{\mathrm{KL}}
\bigl(\operatorname{sg}[\widetilde{\boldsymbol{\pi}}]
\parallel\boldsymbol{\pi}\bigr),
\end{aligned}
\end{equation}
where $E_{\mathrm{traj}}$ encodes a predicted state $\widehat f_{j,r}$ together
with its position query $q_j^+$, and $\operatorname{AttnPool}$ aggregates all
encoded positions into the trajectory representation
$z_r^{\mathrm{hyp}}$. The trajectory-confidence head $g_\pi$ combines this
representation with the global history $z^{-}_{l,t_0}$ to produce $\pi_r$, where
$\operatorname{Softmax}_r$ normalizes over the $R$ candidates.
$\widetilde{\pi}_r$ is the distance-derived target trajectory confidence,
$\tau_M>0$ is its temperature, and
$\boldsymbol{\pi}=(\pi_1,\ldots,\pi_R)$ and
$\widetilde{\boldsymbol{\pi}}=(\widetilde{\pi}_1,\ldots,\widetilde{\pi}_R)$
collect the two trajectory-confidence distributions.
$D_{\mathrm{KL}}$ denotes KL divergence~\cite{kullback1951information}, and
$\operatorname{sg}[\cdot]$ stops gradients through the target distribution;
$\mathcal{L}_{\mathrm{conf}}$ is the resulting trajectory-confidence
calibration loss.
To reduce mode collapse, a pairwise hinge loss enforces a minimum
content-and-statistics distance between candidate trajectories:
\begin{equation}
\begin{aligned}
\mathcal{L}_{\mathrm{div}}
={}&\frac{1}{R(R-1)}
\sum_{\substack{r,r'=1\\r\neq r'}}^{R}
\\
&\quad\times\max\Bigl(0,m_{\mathrm{div}}
-D_{\mathrm{pair}}
(\widehat{\mathcal{F}}^{(r)},\widehat{\mathcal{F}}^{(r')})\Bigr),
\end{aligned}
\end{equation}
where $\mathcal{L}_{\mathrm{div}}$ is the diversity loss,
$D_{\mathrm{pair}}$ compares two complete trajectories in both state spaces,
$r'$ indexes the second candidate, and $m_{\mathrm{div}}>0$ is the required
pairwise margin. The hinge is inactive for sufficiently different candidates
and penalizes only collapsed pairs.
The objective of the delayed future-state stream is
\begin{equation}
\mathcal{L}_{\mathrm{future}}
=\mathcal{L}_{\mathrm{fit}}
+\lambda_{\mathrm{conf}}\mathcal{L}_{\mathrm{conf}}
+\lambda_{\mathrm{div}}\mathcal{L}_{\mathrm{div}},
\end{equation}
where $\mathcal{L}_{\mathrm{future}}$ is the delayed future-state stream
objective, while $\lambda_{\mathrm{conf}}$ and $\lambda_{\mathrm{div}}$ weight
the trajectory-confidence and diversity losses.

\subsection{Survival-Based Watch-Time Predictor}

Given $R$ candidate future trajectories and their trajectory confidences
$\{\pi_r\}_{r=1}^{R}$, LiveCast establishes two levels of correspondence in
sequence. First, intra-trajectory temporal correspondence maps future-state
positions along the live room's natural timeline to stage-specific exit risks
along the user's relative viewing timeline, such that each candidate trajectory
induces a conditional watch-time distribution. Inter-trajectory distributional
correspondence then marginalizes these conditional distributions according to
the candidate trajectory confidences.

\subsubsection{Intra-Trajectory Temporal Correspondence}

Predicted content, statistics, and position form a future token. User,
user--room, request, and historical representations determine the baseline
exit logit at each nonterminal watch stage $k=1,\ldots,K-1$:
\begin{equation}
\begin{aligned}
\widehat g_{j,r}
&=E_{\mathrm{future}}^{S}
([\widehat y_{j,r}^{c,+};\widehat y_{j,r}^{b,+};q_j^+]),\\
z_{u,l}^{\mathrm{user}}
&=\operatorname{MLP}_{\mathrm{user}}
([e_u;e_{u,l};e_{\mathrm{ctx}};z^{-}_{l,t_0}]),\\
a_{u,l,k}^{\mathrm{base}}
&=f_{\mathrm{base}}([z_{u,l}^{\mathrm{user}};e_k^{\mathrm{dur}}]),
\end{aligned}
\end{equation}
where $E_{\mathrm{future}}^{S}$ is the future-token encoder of the survival
branch, and $\widehat g_{j,r}$ is its representation of the predicted content,
statistics, and position at future position $j$. The embeddings $e_u$,
$e_{u,l}$, and $e_{\mathrm{ctx}}$ represent the user, user--room interaction,
and request context, respectively. $\operatorname{MLP}_{\mathrm{user}}$
combines them with $z^{-}_{l,t_0}$ into the user-side representation
$z_{u,l}^{\mathrm{user}}$. Finally, $e_k^{\mathrm{dur}}$ is a learnable
embedding of watch stage $k$, and $f_{\mathrm{base}}$ produces its
history-conditioned baseline logit $a_{u,l,k}^{\mathrm{base}}$. This logit
depends only on information available at exposure and is shared by all future
hypotheses.
Future slice $j$ spans $J_j^{\mathrm{future}}=(\eta_{j-1},\eta_j]$, with
$\eta_j=30j$ seconds and $H_F=\eta_J=600$ seconds. For each nonterminal
watch stage $k=1,\ldots,K-1$, both boundaries of
$I_k=(\tau_{k-1},\tau_k]$ are finite. Using the interval centers
$\bar\tau_k$ and $\bar\eta_j$, we define
\begin{equation}
\begin{aligned}
o_{k,j}
&=\frac{|I_k\cap J_j^{\mathrm{future}}|}
{\tau_k-\tau_{k-1}},\\
M_{k,j}^{\mathrm{time}}
&=\mathbb{I}\!\left(\eta_{j-1}<\min(\tau_k,H_F)\right),\\
b_{k,j}^{\mathrm{time}}
&=\lambda_o\log(o_{k,j}+\epsilon)
-\frac{\lambda_d}{H_F}
\left|\min(\bar\tau_k,H_F)-\bar\eta_j\right|,
\end{aligned}
\end{equation}
where $|\cdot|$ measures interval length, and $o_{k,j}$ is the fraction of
$I_k$ overlapping future slice $j$. $M_{k,j}^{\mathrm{time}}$ is a binary
visibility mask defined by
the indicator $\mathbb{I}(\cdot)$, and $b_{k,j}^{\mathrm{time}}$ is the
temporal alignment bias. The nonnegative weights $\lambda_o$ and $\lambda_d$
control the overlap and center-distance terms, $\epsilon>0$ ensures a finite
logarithm, and $H_F$ is the forecast horizon. Thus, the mask excludes a future
slice that begins after the watch stage has ended, while the distance term
smoothly ranks multiple visible slices. The resulting alignment attention is
\begin{equation}
\begin{aligned}
q_{u,l,k}^{S}
&=W_q[z_{u,l}^{\mathrm{user}};e_k^{\mathrm{dur}}],\\
(k_{j,r}^{F},v_{j,r}^{F})
&=(W_K\widehat g_{j,r},W_V\widehat g_{j,r}),\\
c_{u,l,k,j,r}
&=\frac{(q_{u,l,k}^{S})^\top k_{j,r}^{F}}{\sqrt d}
+b_{k,j}^{\mathrm{time}}+\log M_{k,j}^{\mathrm{time}},\\
\alpha_{u,l,k,j,r}
&=\operatorname{Softmax}_{j}(c_{u,l,k,j,r}),\\
\phi_{u,l,k,r}
&=\sum_{j=1}^{J}\alpha_{u,l,k,j,r}v_{j,r}^{F},
\end{aligned}
\end{equation}
where $W_q$, $W_K$, and $W_V$ are learned projections that produce the stage
query $q_{u,l,k}^{S}$, key $k_{j,r}^{F}$, and value $v_{j,r}^{F}$. The scalar
$c_{u,l,k,j,r}$ is the alignment
logit, $d$ is the key dimension, $\alpha_{u,l,k,j,r}$ is the corresponding
softmax weight over future position $j$, and $\phi_{u,l,k,r}$ is the resulting
stage-aligned future representation. We set
$\log M_{k,j}^{\mathrm{time}}=-\infty$ for masked positions. The aligned
representation corrects the baseline logit as
\begin{equation}
\begin{aligned}
\Delta a_{u,l,k,r}^{\mathrm{future}}
&=f_{\mathrm{future}}
([z_{u,l}^{\mathrm{user}};e_k^{\mathrm{dur}};\phi_{u,l,k,r}]),\\
\omega_k
&=\exp\!\left[-\frac{\max(0,\tau_{k-1}-H_F)}{\kappa}\right],\\
h_{u,l,k,r}
&=\sigma\!\left(a_{u,l,k}^{\mathrm{base}}
+\omega_k\Delta a_{u,l,k,r}^{\mathrm{future}}\right),
\qquad 1\leq k<K,
\end{aligned}
\end{equation}
where $f_{\mathrm{future}}$ produces the future-dependent residual logit
$\Delta a_{u,l,k,r}^{\mathrm{future}}$, and $\omega_k$ gates this residual
according to the start time $\tau_{k-1}$ of stage $k$.
$\kappa>0$ is the decay scale, $\sigma(\cdot)$ is the sigmoid function, and
$h_{u,l,k,r}$ is the exit hazard for user $u$, room $l$, stage $k$, and
candidate $r$. Within the forecast horizon, $\omega_k=1$ and the predicted
future fully contributes to the hazard. Beyond that horizon, its influence
decays smoothly so that unsupported long-range predictions do not dominate the
history-conditioned baseline.
Using the construction in Section~3, candidate $r$ induces
\begin{equation}
\begin{aligned}
S_{u,l,k,r}
&=\prod_{q=1}^{k}(1-h_{u,l,q,r}),
\qquad 1\leq k<K,\\
p_{u,l,k,r}
&=
\begin{cases}
S_{u,l,k-1,r}h_{u,l,k,r}, & 1\leq k<K,\\
S_{u,l,K-1,r}, & k=K,
\end{cases}
\end{aligned}
\end{equation}
where $S_{u,l,k,r}$ is the probability of surviving through nonterminal stage
$k$ under trajectory $r$, with $S_{u,l,0,r}=1$, and $q$ is the dummy stage
index in the product. $p_{u,l,k,r}$ is the probability of exiting in interval
$I_k$. The terminal interval $I_K=(\tau_{K-1},+\infty)$ has no exit hazard or
temporal alignment; it only receives the remaining tail mass
$p_{u,l,K,r}=S_{u,l,K-1,r}$. This conditional distribution is normalized by
design.

\subsubsection{Inter-Trajectory Distributional Correspondence}

The candidate trajectories and their trajectory confidences are fixed inputs
in the real-time watch stream. With
$\bar\pi_r=\operatorname{sg}[\pi_r]$, LiveCast mixes the
complete conditional distributions:
\begin{equation}
S_{u,l,k}^{S}
=\sum_{r=1}^{R}\bar\pi_rS_{u,l,k,r},
\qquad
p_{u,l,k}^{S}
=\sum_{r=1}^{R}\bar\pi_rp_{u,l,k,r},
\end{equation}
where $\bar\pi_r$ is the stop-gradient trajectory confidence, and
$S_{u,l,k}^{S}$ and $p_{u,l,k}^{S}$ are the marginalized survival and exit
probabilities of the survival branch, respectively. Mixing distributions
rather than hazards is essential because the hazard-to-survival conversion is
nonlinear. The mixture preserves both the within-trajectory viewing process
and the uncertainty across alternative futures.
For a completed session, the objective is
\begin{equation}
\begin{aligned}
\widehat T_{u,l}
&=\sum_{k=1}^{K}\mu_kp_{u,l,k}^{S},\\
\mathcal{L}_{\mathrm{surv}}^{S}
&=-\log p_{u,l,k^\star(T)}^{S},\\
\mathcal{L}_{\mathrm{res}}
&=\frac{1}{(K-1)R}
\sum_{k=1}^{K-1}\sum_{r=1}^{R}
\bigl(\Delta a_{u,l,k,r}^{\mathrm{future}}\bigr)^2,\\
\mathcal{L}_{\mathrm{dur}}
&=\mathcal{L}_{\mathrm{surv}}^{S}
+\lambda_{\mathrm{res}}\mathcal{L}_{\mathrm{res}},
\end{aligned}
\end{equation}
where $\widehat T_{u,l}$ is the expected watch-time estimate, $\mu_k$ is the
representative duration of interval $I_k$, and $k^\star(T)$ maps the observed
watch time $T$ to its exit interval. $\mathcal{L}_{\mathrm{surv}}^{S}$ is the
negative log-likelihood of that interval, while
$\mathcal{L}_{\mathrm{res}}$ averages the squared future residuals over the
first $K-1$ intervals and all $R$ candidates. The coefficient
$\lambda_{\mathrm{res}}\geq0$ weights this regularizer, and
$\mathcal{L}_{\mathrm{dur}}$ is the total real-time watch stream objective.
The residual penalty keeps future corrections small unless supported by
watch-time evidence.
No candidate-matching label is required. The mixture likelihood induces the
posterior responsibility
\begin{equation}
\Gamma_{u,l,r}
=
\frac{\bar\pi_rp_{u,l,k^\star(T),r}}
{\sum_{r'=1}^{R}\bar\pi_{r'}p_{u,l,k^\star(T),r'}},
\end{equation}
where $\Gamma_{u,l,r}$ is the posterior responsibility of candidate $r$ for
the observed session and $r'$ is the summation index over all candidates. It
gives larger gradient weight to candidates that better explain the observed
exit interval. Candidate specialization therefore emerges as a soft
assignment from the mixture likelihood rather than from an external label.

\subsection{Dual-Stream Joint Learning}

The delayed future-state stream uses
$\mathcal{D}_F=(l,t_0,\mathcal{H}^{-}_{l,t_0},\mathcal{F}^{+}_{l,t_0})$
after the future states become available and updates the multi-scale historical
encoder and probabilistic future-state forecaster. The real-time watch stream forms
$\mathcal{D}_{\mathrm{RT}}=(u,l,t_0,\mathcal{H}^{-}_{l,t_0},T,
\mathrm{ver}_{t_0})$ after the user exits. It retrieves the trajectories,
their trajectory confidences, and historical representation produced by the
recorded version of the multi-scale historical encoder and probabilistic
future-state forecaster, and updates only the survival-based watch-time predictor.
Let the two parameter sets be $\theta_F$ and $\theta_S$, respectively. Their
objectives are
\begin{equation}
\begin{aligned}
\min_{\theta_F}\quad
&\mathbb{E}_{\mathcal{D}_F}[\mathcal{L}_{\mathrm{future}}],\\
\min_{\theta_S}\quad
&\mathbb{E}_{\mathcal{D}_{\mathrm{RT}}}
\!\left[
\mathcal{L}_{\mathrm{dur}}
\left(\theta_S;
\operatorname{sg}\!\left[
G_{\theta_F}^{\mathrm{ver}_{t_0}}(\mathcal{H}^{-}_{l,t_0})
\right]\right)
\right],
\end{aligned}
\end{equation}
where $\mathbb{E}_{\mathcal{D}}$ denotes expectation over training set
$\mathcal{D}$, and $G_{\theta_F}^{\mathrm{ver}_{t_0}}$ comprises the
multi-scale historical encoder and probabilistic future-state forecaster with
parameters $\theta_F$ at the version $\mathrm{ver}_{t_0}$ recorded at exposure
time. The first optimization updates these two modules using
$\mathcal{L}_{\mathrm{future}}$ on $\mathcal{D}_F$; the second updates the
survival-based watch-time predictor with parameters $\theta_S$ using
$\mathcal{L}_{\mathrm{dur}}$ on $\mathcal{D}_{\mathrm{RT}}$. Version matching
makes the live-room-side inputs consistent with exposure time, while
$\operatorname{sg}$ prevents watch-time labels from updating the multi-scale
historical encoder or probabilistic future-state forecaster. Conversely, actual
future states supervise only $\theta_F$.

%% file: section/experiments.tex
\section{Experiments}

We conduct comprehensive offline experiments and an online A/B test to answer the following research questions.
\begin{itemize}
    \item RQ1: Does LiveCast outperform state-of-the-art baselines of watch-time prediction?
    \item RQ2: Does LiveCast significantly improve engagement in an industrial live-stream ranking system?
    \item RQ3: How much does each component of LiveCast contribute to the overall performance?
    \item RQ4: How sensitive is LiveCast to its key hyperparameters?
\end{itemize}

\subsection{Experimental Settings}

\subsubsection{Datasets}

We construct the training and test sets from large-scale production logs of the live-streaming platform in Kuaishou App.
The dataset covers seven consecutive days and comprises 25,733 users, 94,404 live streams, and 179,123 user–live-stream interactions.
For each interaction, we retain user features, basic streamer profile features, 20 consecutive multimodal slices and 5 statistical slices before exposure, together with 20 multimodal slices ($J_c=20$) and 5 statistical slices ($J_b=5$) after exposure.
We split the data strictly in chronological order, using the first five days for training, the sixth day for validation, and the seventh day for testing.
All subsequent offline experiments and ablation studies use this dataset.
To support research on dynamic live-stream recommendation and watch-time modeling, we are preparing an anonymized research version of the offline dataset for public release.

\subsubsection{Baselines}

For a rigorous evaluation, we reproduce representative watch-time prediction methods and group them into three prevailing modeling paradigms.
Direct regression methods predict point estimates of continuous watch time, including value regression (VR) and weighted logistic regression (WLR)~\cite{covington2016youtube}.
Discretization and ordinal regression methods partition continuous watch time into intervals and predict the resulting labels through multiclass classification or progressive tasks that preserve the ordinal structure, including MULTICLASS, TPM~\cite{lin2023tpm}, CREAD~\cite{sun2024cread}, and PTPM~\cite{chen2025ptpm}.
Distributional and generative regression methods model watch time using parametric probability distributions, discrete token generation, or continuous latent-variable generation, including EGMN~\cite{zhao2025egmn}, GR~\cite{ma2026gr}, and FlowTime~\cite{ma2026flowtime}.
Detailed descriptions of the compared methods are provided in Appendix~\ref{sec:baseline_details}.

\subsubsection{Metrics}

Following prior work~\cite{ma2026gr,ma2026flowtime, yang2026dadf, zhao2025egmn}, we use MAE and XAUC to evaluate offline performance.
These metrics measure point-estimation accuracy and ranking consistency, respectively.

\subsubsection{Implementation Details}

All models are trained for 20 epochs using the Adam optimizer~\cite{kingma2014adam} with $\beta_1=0.9$ and $\beta_2=0.999$, a batch size of 1,024, and a learning rate of $10^{-3}$.
For a fair comparison, we use the optimal hyperparameter settings reported in the original papers for all baselines.

\subsection{Main Results (RQ1 \& RQ2)}

\subsubsection{Offline Main Results (RQ1)}

\begin{table}[t]
    \centering
    \caption{Offline watch-time prediction results. The best and second-best results are shown in bold and underline, respectively. $\uparrow$ indicates that higher values are better, while $\downarrow$ indicates the opposite.}
    \label{tab:offline_main_results}
    \small
    \setlength{\tabcolsep}{3pt}
    \begin{tabular}{@{}llcc@{}}
        \toprule
        Paradigm & Method & MAE (s) $\downarrow$ & XAUC $\uparrow$ \\
        \midrule
        \multirow{2}{*}{\shortstack[l]{Direct\\Regression}}
        & VR (\textit{value regression}) & 109.9586 & 0.5549 \\
        & WLR~\cite{covington2016youtube} (\textit{RecSys'16}) & 120.5338 & 0.6213 \\
        \midrule
        \multirow{4}{*}{\shortstack[l]{Discretization\\and Ordinal\\Regression}}
        & MULTICLASS (\textit{Production}) & 125.0548 & 0.6177 \\
        & TPM~\cite{lin2023tpm} (\textit{KDD'23}) & 111.5393 & 0.6232 \\
        & CREAD~\cite{sun2024cread} (\textit{AAAI'24}) & 118.2541 & 0.6143 \\
        & PTPM~\cite{chen2025ptpm} (\textit{CIKM'25}) & 131.0972 & 0.5932 \\
        \midrule
        \multirow{3}{*}{\shortstack[l]{Distributional\\and Generative\\Regression}}
        & EGMN~\cite{zhao2025egmn} (\textit{RecSys'25}) & \underline{103.0585} & \underline{0.6390} \\
        & GR~\cite{ma2026gr} (\textit{WWW'26}) & 161.8386 & 0.5421 \\
        & FlowTime~\cite{ma2026flowtime} (\textit{KDD'26}) & 106.9814 & 0.6309 \\
        \midrule
        & \textbf{LiveCast} (\textit{Ours}) & \textbf{99.8373} & \textbf{0.6459} \\
        \bottomrule
    \end{tabular}
\end{table}

Table~\ref{tab:offline_main_results} summarizes the offline watch-time prediction results.
LiveCast achieves the best performance on both metrics, with an MAE of 99.84 and an XAUC of 0.65.
Compared with EGMN, the strongest baseline on both metrics, LiveCast reduces MAE by 3.13\% and improves XAUC by 1.08\%.
These simultaneous gains indicate that LiveCast improves both pointwise watch-time estimation accuracy and within-user ranking quality.

The baseline methods generally exhibit limited performance in this dynamic live-streaming setting.
Regression and discretization methods primarily rely on fixed representations or coarse duration targets, while distributional and generative methods focus on outcome uncertainty without explicitly modeling exposure-dependent future-state evolution.
Consequently, these methods have limited ability to jointly capture dynamic content evolution and user retention across different watch stages.

\subsubsection{Online A/B Test (RQ2)}

We deploy LiveCast in the final-ranking stage of Kuaishou's live-stream recommendation system.
The control group uses the production MULTICLASS watch-time model, whereas the treatment group replaces the baseline watch-time score with the expected watch time predicted by LiveCast.
Following standard practices for large-scale online controlled experiments~\cite{kohavi2013online}, the experiment runs for seven days on production traffic using an overlapping experimentation infrastructure~\cite{tang2010overlapping}.

\begin{table}[t]
    \centering
    \caption{ Online A/B test performance in live-streaming services of Kuaishou. ($ p < 0.05$ for all metrics.)}
    \label{tab:online_results}
    \begin{tabular}{@{}lc@{}}
        \toprule
        Metric & Relative Improvement \\
        \midrule
        Watch Time & +0.719\% \\
        Effective View & +0.551\% \\
        Long View & +1.205\% \\
        \bottomrule
    \end{tabular}
\end{table}

As shown in Table~\ref{tab:online_results}, LiveCast improves Watch Time by 0.719\%, Effective View by 0.551\%, and Long View by 1.205\%.
Together, these gains demonstrate improvements in both viewing duration and
quality, and validate the practical value of LiveCast.

\subsection{Ablation Study (RQ3)}

We evaluate three ablation variants of LiveCast.
The w/o PFSF variant removes the probabilistic future-state forecaster.
The w/o ITTC variant replaces alignment attention with mean pooling over
future positions within each candidate future trajectory. Each trajectory's pooled future
representation is shared across watch stages, while the user-side representation,
watch-stage embeddings, survival-based watch-time predictor, and inter-trajectory
distributional correspondence are retained.
The w/o ITDC variant averages future-state features across candidate
future trajectories at each future position, weighted by their trajectory
confidences. Intra-trajectory temporal correspondence and the survival-based
watch-time predictor then map this single future trajectory to one conditional
watch-time distribution, replacing marginalization over trajectory-conditioned
watch-time distributions.

\begin{table}[t]
    \centering
    \small
    \setlength{\tabcolsep}{2.5pt}
    \caption{LiveCast ablations. ``w/o'' represents ``without''.
    $\Delta$ denotes percentage changes relative to full LiveCast.}
    \label{tab:ablation_results}
    \begin{tabular}{@{}lcccc@{}}
        \toprule
        Method & MAE (s) $\downarrow$ & $\Delta$MAE (\%) &
        XAUC $\uparrow$ & $\Delta$XAUC (\%) \\
        \midrule
        \textbf{LiveCast} & \textbf{99.837} & -- &
        \textbf{0.6459} & -- \\
        w/o PFSF & 102.121 & +2.287 & 0.6311 & -2.291 \\
        w/o ITTC & 102.098 & +2.264 & 0.6313 & -2.260 \\
        w/o ITDC & 101.044 & +1.209 & 0.6392 & -1.037 \\
        \bottomrule
    \end{tabular}
\end{table}

As shown in Table~\ref{tab:ablation_results}, every ablation increases MAE and decreases XAUC.
Removing PFSF causes the largest degradation, increasing MAE by 2.287\% and decreasing XAUC by 2.291\%, which indicates that future-state forecasting provides useful information beyond the observed history.
Removing ITTC increases MAE by 2.264\% and decreases XAUC by 2.260\%, showing that a global trajectory representation cannot fully capture the stage-specific effects of future states.
Removing ITDC increases MAE by 1.209\% and decreases XAUC by 1.037\%, indicating that the inter-trajectory distributional correspondence module plays an important role in preserving uncertainty across candidate future trajectories through distribution-level marginalization.

\subsection{Hyper-Parameter Analysis (RQ4)}

\begin{figure}[t]
    \centering
    \includegraphics[width=\columnwidth]{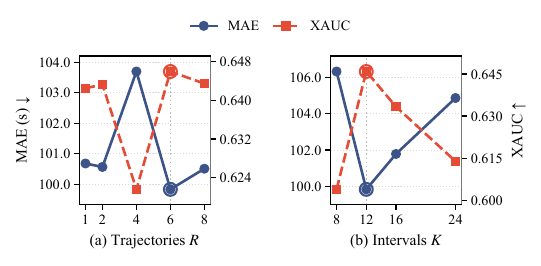}
    \Description{Two line charts showing the effects of the number of candidate future trajectories and the number of survival intervals on MAE and XAUC.}
    \caption{Effects of (a) candidate trajectory count $R$ and (b) survival
    interval count $K$ on offline prediction. Blue solid curves show MAE in
    seconds (left axes; lower is better), and red dashed curves show XAUC
    (right axes; higher is better). The best setting in each sweep ($R=6$ or $K=12$) is highlighted.}
    \label{fig:hyperparameter_analysis}
\end{figure}

Figure~\ref{fig:hyperparameter_analysis} examines the sensitivity of LiveCast to the number of candidate future trajectories $R$ and the number of survival intervals $K$.
For $R$, LiveCast achieves the lowest MAE and the highest XAUC at $R=6$.
The performance varies non-monotonically across the tested values, and increasing $R$ from 6 to 8 yields no further improvement.
This result indicates that simply generating more candidate trajectories does not necessarily improve prediction accuracy after sufficient future trajectories have been represented.
The corresponding inference-efficiency analysis is provided in Appendix~\ref{sec:inference_efficiency}.

For $K$, LiveCast achieves the best performance at $K=12$.
Compared with $K=8$, this setting reduces MAE by 6.109\% and improves XAUC by 6.955\%.
This result indicates that a coarse temporal discretization provides insufficient resolution for modeling the watch-time distribution.
Increasing $K$ to 16 or 24 also degrades both metrics, which is consistent with the increased data sparsity caused by finer temporal discretization.

%% file: section/conclusion.tex
\section{Conclusion}

In this work, we presented LiveCast, a unified framework that integrates probabilistic future-state forecasting with discrete-time survival analysis for live-stream watch-time prediction.
By aligning future-state positions with watch stages and marginalizing trajectory-conditioned watch-time distributions according to confidence scores, LiveCast captures both temporal correspondence within trajectories and uncertainty across possible futures.
Offline experiments show that LiveCast improves pointwise prediction accuracy and ranking quality over state-of-the-art baselines.
A seven-day online A/B test further yields consistent gains in Watch Time, Effective View, and Long View, demonstrating the practical value of trajectory-aware watch-time modeling in production.

%% file: section/appendix.tex
\appendix

\section{Experimental Details}

\subsection{Baselines}
\label{sec:baseline_details}

Details about these compared methods are as follows:

\paragraph{Direct regression methods.}
VR is a value-regression baseline that directly predicts continuous watch time by minimizing a regression loss.
WLR~\cite{covington2016youtube} trains a weighted logistic regression model using watch time as the positive-sample weight and converts the predicted weighted engagement probability into expected watch time.

\paragraph{Discretization and ordinal modeling methods.}
MULTICLASS is the current online baseline.
It discretizes continuous watch time into six mutually exclusive intervals: $(0,1]$, $(1,3]$, $(3,10]$, $(10,60]$, $(60,300]$, and $(300,+\infty)$.
The model is trained using one-hot labels and softmax cross-entropy.
During inference, the conditional mean of each interval in the training set is used as its representative value, and the expected watch time is recovered by weighting these values with the predicted interval probabilities.
TPM~\cite{lin2023tpm} organizes ordered watch-time intervals into a binary tree and progressively determines the interval containing the watch time through a set of conditionally dependent classification tasks.
CREAD~\cite{sun2024cread} is a classification-restoration framework that balances the classification error and the continuous-duration restoration error through error-adaptive discretization.
PTPM~\cite{chen2025ptpm} adaptively prunes a global duration tree according to the user-content context, thereby learning personalized ordinal interval partitions and prediction paths.

\paragraph{Distributional and generative methods.}
EGMN~\cite{zhao2025egmn} assumes that watch time follows an exponential-Gaussian mixture distribution.
It separately models the global skewness caused by rapid exits and the fine-grained distributional differences induced by distinct user-video interaction patterns.
GR~\cite{ma2026gr} uses structured discretization to encode continuous watch time into a nearly lossless sequence of temporal tokens and employs an autoregressive generator to predict the sequence step by step.
FlowTime~\cite{ma2026flowtime} is a continuous generative method for watch-time prediction that uses a single-step generative variational autoencoder and a normalizing-flow-based personalized prior to model heterogeneous and multimodal watch-time distributions.

\subsection{Inference-Efficiency Analysis of \texorpdfstring{$R$}{R}}
\label{sec:inference_efficiency}

\begin{figure}[htbp]
    \centering
    \includegraphics[width=\columnwidth]{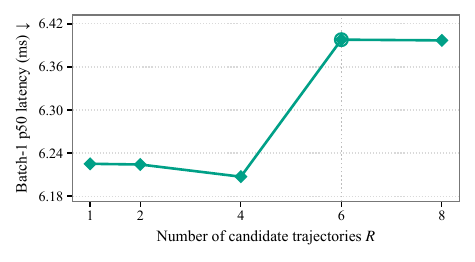}
    \Description{A line chart showing Batch-1 p50 inference latency for different numbers of candidate future trajectories.}
    \caption{Batch-1 p50 inference latency for different numbers of candidate future trajectories $R$. Lower values are better; the dotted line marks the selected setting $R=6$.}
    \label{fig:hyperparameter_latency}
\end{figure}

As shown in Figure~\ref{fig:hyperparameter_latency}, the Batch-1 p50 latency remains within 6.207--6.398 ms across all tested values of $R$.
The latency at $R=6$ is only 0.173 ms higher than that at $R=1$, and increasing $R$ from 6 to 8 introduces no additional latency.
These results indicate that modeling multiple candidate future trajectories incurs limited inference overhead.

%% file: main.bbl

\begin{thebibliography}{33}

%%% the Web address.

\ifx \showCODEN    \undefined \def \showCODEN     #1{\unskip}     \fi
\ifx \showISBNx    \undefined \def \showISBNx     #1{\unskip}     \fi
\ifx \showISBNxiii \undefined \def \showISBNxiii  #1{\unskip}     \fi
\ifx \showISSN     \undefined \def \showISSN      #1{\unskip}     \fi
\ifx \showLCCN     \undefined \def \showLCCN      #1{\unskip}     \fi
\ifx \shownote     \undefined \def \shownote      #1{#1}          \fi
\ifx \showarticletitle \undefined \def \showarticletitle #1{#1}   \fi
\ifx \showURL      \undefined \def \showURL       {\relax}        \fi
% invisible to TeX
\providecommand\bibfield[2]{#2}
\providecommand\bibinfo[2]{#2}
\providecommand\natexlab[1]{#1}
\providecommand\showeprint[2][]{arXiv:#2}

\bibitem[Bhattacharyya et~al\mbox{.}(2018)]%
        {bhattacharyya2018bestofmany}
\bibfield{author}{\bibinfo{person}{Apratim Bhattacharyya},
  \bibinfo{person}{Bernt Schiele}, {and} \bibinfo{person}{Mario Fritz}.}
  \bibinfo{year}{2018}\natexlab{}.
\newblock \showarticletitle{Accurate and Diverse Sampling of Sequences Based on
  a ``Best of Many'' Sample Objective}. In
  \bibinfo{booktitle}{\emph{Proceedings of the IEEE Conference on Computer
  Vision and Pattern Recognition}}. \bibinfo{publisher}{IEEE},
  \bibinfo{pages}{8485--8493}.
\newblock
\href{https://doi.org/10.1109/CVPR.2018.00885}{doi:\nolinkurl{10.1109/CVPR.2018.00885}}


\bibitem[Cao et~al\mbox{.}(2024)]%
        {cao2024momentcross}
\bibfield{author}{\bibinfo{person}{Jiangxia Cao}, \bibinfo{person}{Shen Wang},
  \bibinfo{person}{Yue Li}, \bibinfo{person}{Shenghui Wang},
  \bibinfo{person}{Jian Tang}, \bibinfo{person}{Shiyao Wang},
  \bibinfo{person}{Shuang Yang}, \bibinfo{person}{Zhaojie Liu}, {and}
  \bibinfo{person}{Guorui Zhou}.} \bibinfo{year}{2024}\natexlab{}.
\newblock \showarticletitle{{Moment\&Cross}: Next-Generation Real-Time
  Cross-Domain {CTR} Prediction for Live-Streaming Recommendation at
  {Kuaishou}}.
\newblock \bibinfo{journal}{\emph{arXiv preprint arXiv:2408.05709}}
  (\bibinfo{year}{2024}).
\newblock
\showeprint[arxiv]{2408.05709}~[cs.IR]
\href{https://doi.org/10.48550/arXiv.2408.05709}{doi:\nolinkurl{10.48550/arXiv.2408.05709}}


\bibitem[Cao et~al\mbox{.}(2026)]%
        {cao2026foresight}
\bibfield{author}{\bibinfo{person}{Jiangxia Cao}, \bibinfo{person}{Ruochen
  Yang}, \bibinfo{person}{Xiang Chen}, \bibinfo{person}{Changxin Lao},
  \bibinfo{person}{Yueyang Liu}, \bibinfo{person}{Yusheng Huang},
  \bibinfo{person}{Yuanhao Tian}, \bibinfo{person}{Xiangyu Wu},
  \bibinfo{person}{Shuang Yang}, \bibinfo{person}{Zhaojie Liu}, {and}
  \bibinfo{person}{Guorui Zhou}.} \bibinfo{year}{2026}\natexlab{}.
\newblock \showarticletitle{Foresight Prediction Enhanced Live-Streaming
  Recommendation}. In \bibinfo{booktitle}{\emph{Proceedings of the Nineteenth
  ACM International Conference on Web Search and Data Mining}}.
  \bibinfo{publisher}{Association for Computing Machinery},
  \bibinfo{pages}{1078--1082}.
\newblock
\href{https://doi.org/10.1145/3773966.3779372}{doi:\nolinkurl{10.1145/3773966.3779372}}


\bibitem[Chen et~al\mbox{.}(2025)]%
        {chen2025ptpm}
\bibfield{author}{\bibinfo{person}{Xiaokai Chen}, \bibinfo{person}{Xiao Lin},
  \bibinfo{person}{Changcheng Li}, {and} \bibinfo{person}{Peng Jiang}.}
  \bibinfo{year}{2025}\natexlab{}.
\newblock \showarticletitle{Personalized Tree-Based Progressive Regression
  Model for Watch-Time Prediction in Short Video Recommendation}. In
  \bibinfo{booktitle}{\emph{Proceedings of the 34th ACM International
  Conference on Information and Knowledge Management}}.
  \bibinfo{pages}{5609--5616}.
\newblock
\href{https://doi.org/10.1145/3746252.3761538}{doi:\nolinkurl{10.1145/3746252.3761538}}


\bibitem[Covington et~al\mbox{.}(2016)]%
        {covington2016youtube}
\bibfield{author}{\bibinfo{person}{Paul Covington}, \bibinfo{person}{Jay
  Adams}, {and} \bibinfo{person}{Emre Sargin}.}
  \bibinfo{year}{2016}\natexlab{}.
\newblock \showarticletitle{Deep Neural Networks for {{YouTube}}
  Recommendations}. In \bibinfo{booktitle}{\emph{Proceedings of the 10th ACM
  Conference on Recommender Systems}}. \bibinfo{publisher}{Association for
  Computing Machinery}, \bibinfo{pages}{191--198}.
\newblock
\href{https://doi.org/10.1145/2959100.2959190}{doi:\nolinkurl{10.1145/2959100.2959190}}


\bibitem[Deng et~al\mbox{.}(2023)]%
        {deng2023contentctr}
\bibfield{author}{\bibinfo{person}{Jiaxin Deng}, \bibinfo{person}{Dong Shen},
  \bibinfo{person}{Shiyao Wang}, \bibinfo{person}{Xiangyu Wu},
  \bibinfo{person}{Fan Yang}, \bibinfo{person}{Guorui Zhou}, {and}
  \bibinfo{person}{Gaofeng Meng}.} \bibinfo{year}{2023}\natexlab{}.
\newblock \showarticletitle{{ContentCTR}: Frame-Level Live Streaming
  Click-Through Rate Prediction with Multimodal Transformer}.
\newblock \bibinfo{journal}{\emph{arXiv preprint arXiv:2306.14392}}
  (\bibinfo{year}{2023}).
\newblock
\showeprint[arxiv]{2306.14392}~[cs.IR]
\href{https://doi.org/10.48550/arXiv.2306.14392}{doi:\nolinkurl{10.48550/arXiv.2306.14392}}


\bibitem[Deng et~al\mbox{.}(2024a)]%
        {deng2024highlight}
\bibfield{author}{\bibinfo{person}{Jiaxin Deng}, \bibinfo{person}{Shiyao Wang},
  \bibinfo{person}{Dong Shen}, \bibinfo{person}{Liqin Zhao},
  \bibinfo{person}{Fan Yang}, \bibinfo{person}{Guorui Zhou}, {and}
  \bibinfo{person}{Gaofeng Meng}.} \bibinfo{year}{2024}\natexlab{a}.
\newblock \showarticletitle{A Multimodal Transformer for Live Streaming
  Highlight Prediction}. In \bibinfo{booktitle}{\emph{2024 IEEE International
  Conference on Multimedia and Expo (ICME)}}. \bibinfo{publisher}{IEEE},
  \bibinfo{pages}{1--6}.
\newblock
\href{https://doi.org/10.1109/ICME57554.2024.10687664}{doi:\nolinkurl{10.1109/ICME57554.2024.10687664}}


\bibitem[Deng et~al\mbox{.}(2024b)]%
        {deng2024mmbee}
\bibfield{author}{\bibinfo{person}{Jiaxin Deng}, \bibinfo{person}{Shiyao Wang},
  \bibinfo{person}{Yuchen Wang}, \bibinfo{person}{Jiansong Qi},
  \bibinfo{person}{Liqin Zhao}, \bibinfo{person}{Guorui Zhou}, {and}
  \bibinfo{person}{Gaofeng Meng}.} \bibinfo{year}{2024}\natexlab{b}.
\newblock \showarticletitle{{MMBee}: Live Streaming Gift-Sending
  Recommendations via Multi-Modal Fusion and Behaviour Expansion}. In
  \bibinfo{booktitle}{\emph{Proceedings of the 30th ACM SIGKDD Conference on
  Knowledge Discovery and Data Mining}}. \bibinfo{publisher}{Association for
  Computing Machinery}, \bibinfo{pages}{4896--4905}.
\newblock
\href{https://doi.org/10.1145/3637528.3671511}{doi:\nolinkurl{10.1145/3637528.3671511}}


\bibitem[Gensheimer and Narasimhan(2019)]%
        {gensheimer2019nnet}
\bibfield{author}{\bibinfo{person}{Michael~F. Gensheimer} {and}
  \bibinfo{person}{Balasubramanian Narasimhan}.}
  \bibinfo{year}{2019}\natexlab{}.
\newblock \showarticletitle{A Scalable Discrete-Time Survival Model for Neural
  Networks}.
\newblock \bibinfo{journal}{\emph{PeerJ}}  \bibinfo{volume}{7}
  (\bibinfo{year}{2019}), \bibinfo{pages}{e6257}.
\newblock
\href{https://doi.org/10.7717/peerj.6257}{doi:\nolinkurl{10.7717/peerj.6257}}


\bibitem[Guo et~al\mbox{.}(2026)]%
        {guo2026roommatters}
\bibfield{author}{\bibinfo{person}{Ke Guo}, \bibinfo{person}{Changle Qu},
  \bibinfo{person}{Xiao Zhang}, \bibinfo{person}{Liqin Zhao},
  \bibinfo{person}{Shijun Wang}, \bibinfo{person}{Yanan Niu}, {and}
  \bibinfo{person}{Jun Xu}.} \bibinfo{year}{2026}\natexlab{}.
\newblock \showarticletitle{Room Matters: Dynamic Room-Level Collaboration
  Information Modeling for Live Streaming Recommendation}. In
  \bibinfo{booktitle}{\emph{Proceedings of the ACM Web Conference 2026}}.
  \bibinfo{publisher}{Association for Computing Machinery},
  \bibinfo{pages}{6045--6056}.
\newblock
\href{https://doi.org/10.1145/3774904.3792241}{doi:\nolinkurl{10.1145/3774904.3792241}}


\bibitem[Huber(1964)]%
        {huber1964robust}
\bibfield{author}{\bibinfo{person}{Peter~J. Huber}.}
  \bibinfo{year}{1964}\natexlab{}.
\newblock \showarticletitle{Robust Estimation of a Location Parameter}.
\newblock \bibinfo{journal}{\emph{The Annals of Mathematical Statistics}}
  \bibinfo{volume}{35}, \bibinfo{number}{1} (\bibinfo{year}{1964}),
  \bibinfo{pages}{73--101}.
\newblock
\href{https://doi.org/10.1214/aoms/1177703732}{doi:\nolinkurl{10.1214/aoms/1177703732}}


\bibitem[Jin et~al\mbox{.}(2022)]%
        {jin2022twins}
\bibfield{author}{\bibinfo{person}{Jiarui Jin}, \bibinfo{person}{Xianyu Chen},
  \bibinfo{person}{Yuanbo Chen}, \bibinfo{person}{Weinan Zhang},
  \bibinfo{person}{Renting Rui}, \bibinfo{person}{Zaifan Jiang},
  \bibinfo{person}{Zhewen Su}, {and} \bibinfo{person}{Yong Yu}.}
  \bibinfo{year}{2022}\natexlab{}.
\newblock \showarticletitle{Who to Watch Next: {Two-Side} Interactive Networks
  for Live Broadcast Recommendation}. In \bibinfo{booktitle}{\emph{Proceedings
  of the ACM Web Conference 2022}}. \bibinfo{publisher}{Association for
  Computing Machinery}, \bibinfo{address}{New York, NY, USA},
  \bibinfo{pages}{3206--3216}.
\newblock
\href{https://doi.org/10.1145/3485447.3511939}{doi:\nolinkurl{10.1145/3485447.3511939}}


\bibitem[Kingma and Ba(2014)]%
        {kingma2014adam}
\bibfield{author}{\bibinfo{person}{Diederik~P. Kingma} {and}
  \bibinfo{person}{Jimmy Ba}.} \bibinfo{year}{2014}\natexlab{}.
\newblock \showarticletitle{Adam: A Method for Stochastic Optimization}.
\newblock \bibinfo{journal}{\emph{arXiv preprint arXiv:1412.6980}}
  (\bibinfo{year}{2014}).
\newblock


\bibitem[Kohavi et~al\mbox{.}(2013)]%
        {kohavi2013online}
\bibfield{author}{\bibinfo{person}{Ron Kohavi}, \bibinfo{person}{Alex Deng},
  \bibinfo{person}{Brian Frasca}, \bibinfo{person}{Toby Walker},
  \bibinfo{person}{Ya Xu}, {and} \bibinfo{person}{Nils Pohlmann}.}
  \bibinfo{year}{2013}\natexlab{}.
\newblock \showarticletitle{Online Controlled Experiments at Large Scale}. In
  \bibinfo{booktitle}{\emph{Proceedings of the 19th ACM SIGKDD International
  Conference on Knowledge Discovery and Data Mining}}.
  \bibinfo{pages}{1168--1176}.
\newblock
\href{https://doi.org/10.1145/2487575.2488217}{doi:\nolinkurl{10.1145/2487575.2488217}}


\bibitem[Kullback and Leibler(1951)]%
        {kullback1951information}
\bibfield{author}{\bibinfo{person}{S. Kullback} {and} \bibinfo{person}{R.~A.
  Leibler}.} \bibinfo{year}{1951}\natexlab{}.
\newblock \showarticletitle{On Information and Sufficiency}.
\newblock \bibinfo{journal}{\emph{The Annals of Mathematical Statistics}}
  \bibinfo{volume}{22}, \bibinfo{number}{1} (\bibinfo{year}{1951}),
  \bibinfo{pages}{79--86}.
\newblock
\href{https://doi.org/10.1214/aoms/1177729694}{doi:\nolinkurl{10.1214/aoms/1177729694}}


\bibitem[Lai et~al\mbox{.}(2023)]%
        {lai2023centr}
\bibfield{author}{\bibinfo{person}{Hsu-Chao Lai}, \bibinfo{person}{Philip~S.
  Yu}, {and} \bibinfo{person}{Jiun-Long Huang}.}
  \bibinfo{year}{2023}\natexlab{}.
\newblock \showarticletitle{Learning the Co-Evolution Process on Live Stream
  Platforms with Dual Self-Attention for Next-Topic Recommendations}. In
  \bibinfo{booktitle}{\emph{Proceedings of the 32nd ACM International
  Conference on Information and Knowledge Management}}.
  \bibinfo{publisher}{Association for Computing Machinery},
  \bibinfo{address}{New York, NY, USA}, \bibinfo{pages}{1158--1167}.
\newblock
\href{https://doi.org/10.1145/3583780.3614952}{doi:\nolinkurl{10.1145/3583780.3614952}}


\bibitem[Lin et~al\mbox{.}(2024)]%
        {lin2024cqe}
\bibfield{author}{\bibinfo{person}{Chengzhi Lin}, \bibinfo{person}{Shuchang
  Liu}, \bibinfo{person}{Chuyuan Wang}, {and} \bibinfo{person}{Yongqi Liu}.}
  \bibinfo{year}{2024}\natexlab{}.
\newblock \showarticletitle{Conditional Quantile Estimation for Uncertain Watch
  Time in Short-Video Recommendation}.
\newblock \bibinfo{journal}{\emph{arXiv preprint arXiv:2407.12223}}
  (\bibinfo{year}{2024}).
\newblock
\showeprint[arxiv]{2407.12223}~[cs.LG]
\href{https://doi.org/10.48550/arXiv.2407.12223}{doi:\nolinkurl{10.48550/arXiv.2407.12223}}


\bibitem[Lin et~al\mbox{.}(2023)]%
        {lin2023tpm}
\bibfield{author}{\bibinfo{person}{Xiao Lin}, \bibinfo{person}{Xiaokai Chen},
  \bibinfo{person}{Linfeng Song}, \bibinfo{person}{Jingwei Liu},
  \bibinfo{person}{Biao Li}, {and} \bibinfo{person}{Peng Jiang}.}
  \bibinfo{year}{2023}\natexlab{}.
\newblock \showarticletitle{Tree-Based Progressive Regression Model for
  Watch-Time Prediction in Short-Video Recommendation}. In
  \bibinfo{booktitle}{\emph{Proceedings of the 29th ACM SIGKDD Conference on
  Knowledge Discovery and Data Mining}}. \bibinfo{publisher}{Association for
  Computing Machinery}, \bibinfo{pages}{4497--4506}.
\newblock
\href{https://doi.org/10.1145/3580305.3599919}{doi:\nolinkurl{10.1145/3580305.3599919}}


\bibitem[Lu et~al\mbox{.}(2025)]%
        {lu2025liveforesighter}
\bibfield{author}{\bibinfo{person}{Yucheng Lu}, \bibinfo{person}{Jiangxia Cao},
  \bibinfo{person}{Xu Kuan}, \bibinfo{person}{Wei Cheng}, \bibinfo{person}{Wei
  Jiang}, \bibinfo{person}{Jiaming Zhang}, \bibinfo{person}{Shuang Yang},
  \bibinfo{person}{Zhaojie Liu}, {and} \bibinfo{person}{Liyin Hong}.}
  \bibinfo{year}{2025}\natexlab{}.
\newblock \showarticletitle{{LiveForesighter}: Generating Future Information
  for Live-Streaming Recommendations at {Kuaishou}}.
\newblock \bibinfo{journal}{\emph{arXiv preprint arXiv:2502.06557}}
  (\bibinfo{year}{2025}).
\newblock
\showeprint[arxiv]{2502.06557}~[cs.IR]
\href{https://doi.org/10.48550/arXiv.2502.06557}{doi:\nolinkurl{10.48550/arXiv.2502.06557}}


\bibitem[Ma et~al\mbox{.}(2026a)]%
        {ma2026gr}
\bibfield{author}{\bibinfo{person}{Hongxu Ma}, \bibinfo{person}{Kai Tian},
  \bibinfo{person}{Tao Zhang}, \bibinfo{person}{Xuefeng Zhang},
  \bibinfo{person}{Han Zhou}, \bibinfo{person}{Chenghou Jin},
  \bibinfo{person}{Chunjie Chen}, \bibinfo{person}{Han Li},
  \bibinfo{person}{Jihong Guan}, {and} \bibinfo{person}{Shuigeng Zhou}.}
  \bibinfo{year}{2026}\natexlab{a}.
\newblock \showarticletitle{Generative Regression Based Watch Time Prediction
  for Short-Video Recommendation}. In \bibinfo{booktitle}{\emph{Proceedings of
  the ACM Web Conference 2026}}. \bibinfo{publisher}{Association for Computing
  Machinery}, \bibinfo{pages}{6183--6193}.
\newblock
\href{https://doi.org/10.1145/3774904.3792290}{doi:\nolinkurl{10.1145/3774904.3792290}}


\bibitem[Ma et~al\mbox{.}(2026b)]%
        {ma2026flowtime}
\bibfield{author}{\bibinfo{person}{Hongxu Ma}, \bibinfo{person}{Han Zhou},
  \bibinfo{person}{Chenghou Jin}, \bibinfo{person}{Jie Zhang},
  \bibinfo{person}{Xiaoyu Yang}, \bibinfo{person}{Chunjie Chen},
  \bibinfo{person}{Jihong Guan}, {and} \bibinfo{person}{Shuigeng Zhou}.}
  \bibinfo{year}{2026}\natexlab{b}.
\newblock \showarticletitle{{FlowTime}: Towards Continuous Generative Watch
  Time Prediction via Flow-Based Personalized Priors}. In
  \bibinfo{booktitle}{\emph{Proceedings of the 32nd ACM SIGKDD Conference on
  Knowledge Discovery and Data Mining V.2}}. \bibinfo{publisher}{Association
  for Computing Machinery}.
\newblock
\href{https://doi.org/10.1145/3770855.3818143}{doi:\nolinkurl{10.1145/3770855.3818143}}


\bibitem[Nagpal et~al\mbox{.}(2021)]%
        {nagpal2021deepsurvivalmachines}
\bibfield{author}{\bibinfo{person}{Chirag Nagpal}, \bibinfo{person}{Xinyu Li},
  {and} \bibinfo{person}{Artur Dubrawski}.} \bibinfo{year}{2021}\natexlab{}.
\newblock \showarticletitle{{Deep Survival Machines}: Fully Parametric Survival
  Regression and Representation Learning for Censored Data With Competing
  Risks}.
\newblock \bibinfo{journal}{\emph{IEEE Journal of Biomedical and Health
  Informatics}} \bibinfo{volume}{25}, \bibinfo{number}{8}
  (\bibinfo{year}{2021}), \bibinfo{pages}{3163--3175}.
\newblock
\href{https://doi.org/10.1109/JBHI.2021.3052441}{doi:\nolinkurl{10.1109/JBHI.2021.3052441}}


\bibitem[Rappaz et~al\mbox{.}(2021)]%
        {rappaz2021liverec}
\bibfield{author}{\bibinfo{person}{J{\'e}r{\'e}mie Rappaz},
  \bibinfo{person}{Julian McAuley}, {and} \bibinfo{person}{Karl Aberer}.}
  \bibinfo{year}{2021}\natexlab{}.
\newblock \showarticletitle{Recommendation on Live-Streaming Platforms: Dynamic
  Availability and Repeat Consumption}. In
  \bibinfo{booktitle}{\emph{Proceedings of the 15th ACM Conference on
  Recommender Systems}}. \bibinfo{publisher}{Association for Computing
  Machinery}, \bibinfo{pages}{390--399}.
\newblock
\href{https://doi.org/10.1145/3460231.3474267}{doi:\nolinkurl{10.1145/3460231.3474267}}


\bibitem[Ren et~al\mbox{.}(2019)]%
        {ren2019drsa}
\bibfield{author}{\bibinfo{person}{Kan Ren}, \bibinfo{person}{Jiarui Qin},
  \bibinfo{person}{Lei Zheng}, \bibinfo{person}{Zhengyu Yang},
  \bibinfo{person}{Weinan Zhang}, \bibinfo{person}{Lin Qiu}, {and}
  \bibinfo{person}{Yong Yu}.} \bibinfo{year}{2019}\natexlab{}.
\newblock \showarticletitle{Deep Recurrent Survival Analysis}. In
  \bibinfo{booktitle}{\emph{Proceedings of the Thirty-Third AAAI Conference on
  Artificial Intelligence}}, Vol.~\bibinfo{volume}{33}.
  \bibinfo{publisher}{AAAI Press}, \bibinfo{pages}{4798--4805}.
\newblock
\href{https://doi.org/10.1609/aaai.v33i01.33014798}{doi:\nolinkurl{10.1609/aaai.v33i01.33014798}}


\bibitem[Sun et~al\mbox{.}(2024)]%
        {sun2024cread}
\bibfield{author}{\bibinfo{person}{Jie Sun}, \bibinfo{person}{Zhaoying Ding},
  \bibinfo{person}{Xiaoshuang Chen}, \bibinfo{person}{Qi Chen},
  \bibinfo{person}{Yincheng Wang}, \bibinfo{person}{Kaiqiao Zhan}, {and}
  \bibinfo{person}{Ben Wang}.} \bibinfo{year}{2024}\natexlab{}.
\newblock \showarticletitle{{CREAD}: A Classification-Restoration Framework
  with Error Adaptive Discretization for Watch Time Prediction in Video
  Recommender Systems}.
\newblock \bibinfo{journal}{\emph{Proceedings of the AAAI Conference on
  Artificial Intelligence}} \bibinfo{volume}{38}, \bibinfo{number}{8}
  (\bibinfo{year}{2024}), \bibinfo{pages}{9027--9034}.
\newblock
\href{https://doi.org/10.1609/aaai.v38i8.28752}{doi:\nolinkurl{10.1609/aaai.v38i8.28752}}


\bibitem[Tang et~al\mbox{.}(2010)]%
        {tang2010overlapping}
\bibfield{author}{\bibinfo{person}{Diane Tang}, \bibinfo{person}{Ashish
  Agarwal}, \bibinfo{person}{Deirdre O'Brien}, {and} \bibinfo{person}{Mike
  Meyer}.} \bibinfo{year}{2010}\natexlab{}.
\newblock \showarticletitle{Overlapping Experiment Infrastructure: More,
  Better, Faster Experimentation}. In \bibinfo{booktitle}{\emph{Proceedings of
  the 16th ACM SIGKDD International Conference on Knowledge Discovery and Data
  Mining}}. \bibinfo{pages}{17--26}.
\newblock
\href{https://doi.org/10.1145/1835804.1835810}{doi:\nolinkurl{10.1145/1835804.1835810}}


\bibitem[Vaswani et~al\mbox{.}(2017)]%
        {vaswani2017attention}
\bibfield{author}{\bibinfo{person}{Ashish Vaswani}, \bibinfo{person}{Noam
  Shazeer}, \bibinfo{person}{Niki Parmar}, \bibinfo{person}{Jakob Uszkoreit},
  \bibinfo{person}{Llion Jones}, \bibinfo{person}{Aidan~N. Gomez},
  \bibinfo{person}{{\L}ukasz Kaiser}, {and} \bibinfo{person}{Illia
  Polosukhin}.} \bibinfo{year}{2017}\natexlab{}.
\newblock \showarticletitle{Attention Is All You Need}. In
  \bibinfo{booktitle}{\emph{Advances in Neural Information Processing
  Systems}}, Vol.~\bibinfo{volume}{30}. \bibinfo{publisher}{Curran Associates,
  Inc.}, \bibinfo{pages}{5998--6008}.
\newblock


\bibitem[Yang et~al\mbox{.}(2025)]%
        {yang2025swat}
\bibfield{author}{\bibinfo{person}{Shentao Yang}, \bibinfo{person}{Haichuan
  Yang}, \bibinfo{person}{Linna Du}, \bibinfo{person}{Adithya Ganesh},
  \bibinfo{person}{Bo Peng}, \bibinfo{person}{Boying Liu},
  \bibinfo{person}{Serena Li}, {and} \bibinfo{person}{Ji Liu}.}
  \bibinfo{year}{2025}\natexlab{}.
\newblock \showarticletitle{{SWaT}: Statistical Modeling of Video Watch Time
  through User Behavior Analysis}. In \bibinfo{booktitle}{\emph{Proceedings of
  the 31st ACM SIGKDD Conference on Knowledge Discovery and Data Mining V.1}}.
  \bibinfo{publisher}{Association for Computing Machinery},
  \bibinfo{address}{New York, NY, USA}, \bibinfo{pages}{2768--2778}.
\newblock
\href{https://doi.org/10.1145/3690624.3709415}{doi:\nolinkurl{10.1145/3690624.3709415}}


\bibitem[Yang et~al\mbox{.}(2026)]%
        {yang2026dadf}
\bibfield{author}{\bibinfo{person}{Yiqing Yang}, \bibinfo{person}{Xinlong
  Zhao}, \bibinfo{person}{Zhao Liu}, \bibinfo{person}{Xiao Lv},
  \bibinfo{person}{Ruiming Tang}, \bibinfo{person}{Han Li}, {and}
  \bibinfo{person}{Kun Gai}.} \bibinfo{year}{2026}\natexlab{}.
\newblock \bibinfo{title}{{DADF}: A Distribution-Aware Debiasing Framework for
  Watch-Time Regression in Recommender Systems}.
\newblock
\showeprint[arxiv]{2605.17863}~[cs.IR]
\href{https://doi.org/10.48550/arXiv.2605.17863}{doi:\nolinkurl{10.48550/arXiv.2605.17863}}


\bibitem[Yu et~al\mbox{.}(2021)]%
        {yu2021lsec}
\bibfield{author}{\bibinfo{person}{Sanshi Yu}, \bibinfo{person}{Zhuoxuan
  Jiang}, \bibinfo{person}{Dong-Dong Chen}, \bibinfo{person}{Shanshan Feng},
  \bibinfo{person}{Dongsheng Li}, \bibinfo{person}{Qi Liu}, {and}
  \bibinfo{person}{Jinfeng Yi}.} \bibinfo{year}{2021}\natexlab{}.
\newblock \showarticletitle{Leveraging Tripartite Interaction Information from
  Live Stream E-Commerce for Improving Product Recommendation}. In
  \bibinfo{booktitle}{\emph{Proceedings of the 27th ACM SIGKDD Conference on
  Knowledge Discovery and Data Mining}}. \bibinfo{publisher}{Association for
  Computing Machinery}, \bibinfo{pages}{3886--3894}.
\newblock
\href{https://doi.org/10.1145/3447548.3467151}{doi:\nolinkurl{10.1145/3447548.3467151}}


\bibitem[Zhan et~al\mbox{.}(2022)]%
        {zhan2022d2q}
\bibfield{author}{\bibinfo{person}{Ruohan Zhan}, \bibinfo{person}{Changhua
  Pei}, \bibinfo{person}{Qiang Su}, \bibinfo{person}{Jianfeng Wen},
  \bibinfo{person}{Xueliang Wang}, \bibinfo{person}{Guanyu Mu},
  \bibinfo{person}{Dong Zheng}, \bibinfo{person}{Peng Jiang}, {and}
  \bibinfo{person}{Kun Gai}.} \bibinfo{year}{2022}\natexlab{}.
\newblock \showarticletitle{Deconfounding Duration Bias in Watch-Time
  Prediction for Video Recommendation}. In
  \bibinfo{booktitle}{\emph{Proceedings of the 28th ACM SIGKDD Conference on
  Knowledge Discovery and Data Mining}}. \bibinfo{publisher}{Association for
  Computing Machinery}, \bibinfo{pages}{4472--4481}.
\newblock
\href{https://doi.org/10.1145/3534678.3539092}{doi:\nolinkurl{10.1145/3534678.3539092}}


\bibitem[Zhao et~al\mbox{.}(2024)]%
        {zhao2024cwm}
\bibfield{author}{\bibinfo{person}{Haiyuan Zhao}, \bibinfo{person}{Guohao Cai},
  \bibinfo{person}{Jieming Zhu}, \bibinfo{person}{Zhenhua Dong},
  \bibinfo{person}{Jun Xu}, {and} \bibinfo{person}{Ji-Rong Wen}.}
  \bibinfo{year}{2024}\natexlab{}.
\newblock \showarticletitle{Counteracting Duration Bias in Video Recommendation
  via Counterfactual Watch Time}. In \bibinfo{booktitle}{\emph{Proceedings of
  the 30th ACM SIGKDD Conference on Knowledge Discovery and Data Mining}}.
  \bibinfo{publisher}{Association for Computing Machinery},
  \bibinfo{address}{New York, NY, USA}, \bibinfo{pages}{4455--4466}.
\newblock
\href{https://doi.org/10.1145/3637528.3671817}{doi:\nolinkurl{10.1145/3637528.3671817}}


\bibitem[Zhao et~al\mbox{.}(2025)]%
        {zhao2025egmn}
\bibfield{author}{\bibinfo{person}{Xu Zhao}, \bibinfo{person}{Ruibo Ma},
  \bibinfo{person}{Jiaqi Chen}, \bibinfo{person}{Weiqi Zhao},
  \bibinfo{person}{Ping Yang}, {and} \bibinfo{person}{Yao Hu}.}
  \bibinfo{year}{2025}\natexlab{}.
\newblock \showarticletitle{Multi-Granularity Distribution Modeling for Video
  Watch Time Prediction via Exponential-Gaussian Mixture Network}. In
  \bibinfo{booktitle}{\emph{Proceedings of the Nineteenth ACM Conference on
  Recommender Systems}}. \bibinfo{publisher}{Association for Computing
  Machinery}, \bibinfo{pages}{309--318}.
\newblock
\href{https://doi.org/10.1145/3705328.3748080}{doi:\nolinkurl{10.1145/3705328.3748080}}


\end{thebibliography}
